# Modeling the Dynamic Interplay of Students’ Empathic Responses and Problem-Solving during Interaction with a Role-Playing AI Agent

Hui Shi[2], Yun Lu[3], Peiyu Wang[4], Xinyue Zhao[5], Ran Bi[6], Heng Luo[1]

Corresponding author [1] Email: luoheng@mail.ccnu.edu.cn, Faculty of Artificial Intelligence in Education, Central China Normal University, Wuhan, China.

[2] Email: hshi@ccnu.edu.cn, Faculty of Artificial Intelligence in Education, Central China Normal University, Wuhan, China, ORCID ID: https://orcid.org/0000-0002-7954-5841

[3] Email: ccnu_ly@mails.ccnu.edu.cn, Faculty of Artificial Intelligence in Education, Central China Normal University, Wuhan, China.

[4] Email: wangpeiyu@mails.ccnu.edu.cn, Faculty of Artificial Intelligence in Education, Central China Normal University, Wuhan, China.

[5] Email: xinyue0516@mails.ccnu.edu.cn, Faculty of Artificial Intelligence in Education, Central China Normal University, Wuhan, China.

[6] Email: ran.bi@sas.com, SAS Institute Inc., Cary, North Carolina, United States. ORCID ID: https://orcid.org/0000-0001-5183-4601

**Abstract**

As AI agents become increasingly involved in problem solving, it is important to understand how students coordinate cognitive and social processes when working with them. This study examined how students’ empathic responses and problem-solving behaviors co-occurred over time while they collaborated with a role-playing agent that represented a human stakeholder, i.e., a virtual teacher whose lesson had failed. Fifty-one college students completed a 30-minute consultation with the agent. We coded each student utterance for its empathic response to the teacher’s expressed perspective and its problem-solving behavior. Agent turns served as coding context but were not modeled. Multichannel hidden Markov models identified latent joint states, and sequence analysis with hierarchical clustering described students’ state trajectories. Four joint states emerged: Responsive Solution, Information Inquiry, Critical Diagnosis, and Acknowledging Negotiation. Four exploratory trajectory profiles (Convergent, Prolonged Inquiry, Diversifying, and Cycling) shared a broad movement from inquiry toward solution construction, which partly mirrors the structure of the consultation, but differed in how long inquiry persisted and how often students switched states. The study illustrates how process-oriented learning analytics can describe the joint unfolding of students’ social and cognitive behaviors during interaction with educational agents.

**Notes for Practice**

- Educational agents should support both cognitive problem solving and affective perspective taking rather than focusing only on task completion.
- Students follow different temporal problem-solving pathways, suggesting that adaptive support should respond to students’ evolving interaction patterns rather than assume a single ideal sequence.
- Process-oriented learning analytics can help identify when students remain in information inquiry, move toward causal diagnosis, engage in empathic communications, or construct solutions.

**Keywords**

Student–Agent Collaboration, Collaborative Problem-Solving, Empathy, Hidden Markov Model, Clustering.

---

## 1. Introduction

Working with AI agents is fast becoming a normal part of how students solve problems. Computer agents are already accepted as collaborators in large-scale assessments. For example, PISA 2015 measured students’ collaborative problem-solving (CPS) competency through interaction with simulated agent teammates (OECD, 2017). Generative AI agents have moved beyond providing factual information and can now support students by brainstorming ideas and considering alternative solutions through continuous interaction (Tlili et al., 2023; Wollny et al., 2021). Yet the growing capabilities of AI agents do not necessarily lead to better problem-solving outcomes. Human–AI combinations have shown performance gains only when humans outperformed the AI alone, and losses when the AI outperformed humans (Vaccaro et al., 2024). Unguided reliance on AI’s support has also been linked to metacognitive laziness, reduced agency, and weaker critical thinking (Darvishi et al., 2024; Fan et al., 2025; Zhai et al., 2024). As solving problems with AI agents becomes the norm, education should therefore place greater emphasis on developing students’ own problem-solving abilities.

If students are to remain capable problem solvers when working with AI agents, the human capacities that underpin collaboration deserve closer attention. Empathy, which comprises cognitive perspective taking and affective responding to others’ experiences (Cuff et al., 2016; Davis, 1983), is one of them. CPS requires collaborators to take one another’s perspectives and establish shared understanding (Graesser et al., 2018; Hesse et al., 2015), and empathy has been linked to group problem-solving ability (Yoon et al., 2020) and to the quality of problem construction (Kripal & Reiter-Palmon, 2024).

Empathy is also a relational process that varies across interactions (Main et al., 2017). This matters for AI-supported learning because educational agents increasingly role-play human stakeholders, such as patients or teachers, enabling learners to practice professional problem-solving (Kleinsmith et al., 2015). In such simulations, solving the problem well requires both analyzing it and taking up the represented person’s concerns.

Nevertheless, students’ empathic responses in such interactions remain poorly understood. Existing studies have mostly examined agents’ empathic expressions or users’ perceptions of AI empathy (Liu & Sundar, 2018). Little is known about how students’ empathic responses toward an agent that represents a human stakeholder emerge and change during problem solving, and how they relate to students’ problem-solving behaviors.

To address this gap, we analyzed conversations in which students helped a role-playing virtual teacher understand why her lesson had failed and how to improve it. Only students’ utterances were modeled. The agent’s utterances served as context. We asked:

RQ1: What joint states of empathic responses and problem-solving behaviors characterize students’ turns during interaction with a role-playing agent?

RQ2: What trajectory profiles emerge from students’ sequences of joint states?

## 2. Literature Review

### 2.1. Empathic Responses in Collaborative Problem Solving

Empathy is generally understood as involving cognitive processes, understanding another person’s perspective or mental state, and affective processes, responding emotionally to that person’s experience (Cuff et al., 2016; Davis, 1983; Decety & Jackson, 2004). CPS frameworks treat effective problem-solving as the integration of social and cognitive processes (Graesser et al., 2018; Hesse et al., 2015). Empirically, perspective-taking and empathic concern predicted group problem-solving ability (Yoon et al., 2020), and empathy was associated with the quality and originality of problem construction, which, in turn, mediated the relationship between empathy and solution outcomes (Kripal & Reiter-Palmon, 2024).

What empathy means in interaction with an AI agent needs clarification, because an agent has no experiences of its own. Most human–AI research concerns agents’ empathic expressions (Liu & Sundar, 2018; Ortega-Ochoa et al., 2024) or users’ general perspective-taking ability (Riedl & Weidmann, 2025). The present study concerns a different case, i.e., an agent that role-plays a human stakeholder and expresses that person’s disappointment, concerns, and reasoning. Two lines of work make students’ responses to such an agent meaningful. First, people readily apply social norms to computers that display human-like cues (Nass & Moon, 2000), and agents can be designed to elicit emotional responses from users as if they were experiencing the agent’s situation (Paiva et al., 2017). Second, in professional education, noticing and taking up a stakeholder’s concerns are treated as communicative skills that can be practiced with simulated partners. Medical students, for example, respond to virtual patients’ statements of concern, and observers rate these responses with the criteria used for human patients (Kleinsmith et al., 2015). We therefore examine situated empathic communication toward an anthropomorphized agent that stands in for a human stakeholder, not empathy toward AI as such, nor students’ felt empathy.

## 2.2. Temporal Processes of Empathy and Collaborative Problem-Solving

Prior studies commonly treated empathy as a relatively stable individual characteristic measured through self-report instruments (e.g., Davis, 1983; Winward & Itier, 2026; Yaghoubi Jami et al., 2024). Such an approach provides limited information about how empathy is actually enacted during an unfolding collaborative process. A relational account instead conceptualizes empathy as a process that develops through ongoing engagement with another actor, including attempts to understand the other’s perspective, responses to feedback, and continual adjustments to the interaction (Main et al., 2017). From this perspective, empathic responses are situated manifestations of empathy within particular moments of interaction rather than direct expressions of a fixed empathic disposition. The same individual may therefore display different forms or levels of empathic responding as a collaborative task evolves.

CPS is also a temporal process. Collaborators exchange information, construct representations, propose and evaluate solutions, and regulate their progress as task conditions change (Graesser et al., 2018; Ouyang et al., 2023). Sequence analysis has been increasingly used to identify how problem-solving actions unfold and to distinguish learners who exhibit different temporal patterns (Kleinman et al., 2022). Ouyang et al. (2023) combined multichannel sequence analysis, clustering, epistemic network analysis, and hidden Markov modeling to examine multiple dimensions of CPS simultaneously. Their analyses identified distinct CPS patterns whose cognitive, behavioral, communicative, and socio-emotional characteristics developed differently over time.

## 2.3. Coupling of Empathy and Problem Solving over Time

CPS frameworks cross social and cognitive processes rather than treating them separately. The PISA 2015 framework locates CPS competencies at the intersections of three social processes (establishing and maintaining shared understanding, taking appropriate action, and maintaining team organization) with four problem-solving processes (exploring and understanding, representing and formulating, planning and executing, and monitoring and reflecting) (Hesse et al., 2015; OECD, 2017). Every cognitive step thus carries a social demand, and a joint empathy–problem-solving state can be read as one such intersection. Empathy supplies part of this social demand. Perspective-taking helps collaborators represent the problem as their partner experiences it, which improves problem construction (Kripal & Reiter-Palmon, 2024). In ill-structured problems, a proposal is feasible only if it fits the partner’s constraints. Because empathic responding is relational, it also depends on what the partner discloses at each moment (Main et al., 2017). As a task moves from gathering information to diagnosing causes and proposing solutions, both the cognitive work and the partner’s disclosures change: diagnosis may require questioning the partner’s decisions, which calls for acknowledging her reasoning, whereas solution construction requires taking up her constraints. We therefore expected empathic responses and problem-solving behaviors to form different combinations at different points and students to differ in how they move among these combinations. Frequency counts cannot capture such patterns (Knight et al., 2017), whereas multichannel hidden Markov models infer latent states from co-occurring channels (Helske & Helske, 2019; Helske et al., 2024), and the resulting sequences can be clustered into person-level profiles (Törmänen et al., 2022).

# 3. Method

## 3.1. Study Context and Participants

This study was situated in an instructional design course in which students practiced solving a pedagogical problem. The task centered on a game-based middle school genetics lesson taught by a virtual teacher. Although the lesson had been carefully designed, its implementation did not achieve the intended learning outcomes. The underlying causes were deliberately ambiguous: the middle school students in the lesson showed heterogeneous learning behaviors, while factors related to prior knowledge, task design, classroom management, time, and teacher workload interacted in ways that supported multiple plausible explanations rather than a single correct diagnosis. Participants, therefore, needed to identify relevant evidence, reason about possible causes, and develop feasible instructional improvements.

Rather than a tutor who supplies solutions, the agent role-played the teacher who had taught the lesson, with her professional background, partial knowledge of what had gone wrong, and disappointment about the outcome. The interaction meets the defining features of CPS, in which partners pool understanding and effort to reach a solution (OECD, 2017). The shared goal was to explain why the lesson failed and to agree on revisions the teacher could implement. The partners were interdependent through an information asymmetry: classroom details, such as how students behaved, how time was used, and what constraints the teacher faced, were available only from her and had to be elicited, whereas the pedagogical analysis had to come from students. Both contributed substantively: students formulated causes and solutions, and the agent supplied evidence, evaluated proposals against her classroom constraints, challenged weak reasoning, and asked for alternatives, so proposals were often revised to fit her situation. The collaboration was nevertheless asymmetric, because the agent did not propose solutions herself. She acted as a responsive rather than an equal partner. Her expressions of concern and uncertainty created opportunities for empathic responses alongside problem solving.

The agent was embodied as a three-dimensional female teacher avatar with a synthesized voice and speech-synchronized facial and head movements (Figure 1). Students talked with her in spoken, turn-based conversation for 30 minutes. The agent was built on Qwen2.5-7B (Yang et al., 2024) with a case knowledge base, a role-play system prompt specifying her knowledge and emotional state, and dialogic strategies developed in a formative project (Shi et al., 2026). These strategies gave the consultation a loose three-phase structure: (a) information gathering, in which she answered questions about the lesson and voiced her disappointment and uncertainty; (b) diagnosis, in which she asked students why the lesson had failed and sometimes defended her decisions; and (c) improvement, in which she requested concrete suggestions and questioned their feasibility. Because these agent moves elicited particular student behaviors, every student turn was coded alongside the preceding agent turn (Section 3.2), and the states and trajectories are interpreted with this structure in mind.

To check that the agent sustained a plausible consultation, two researchers audited all 3,957 agent utterances in the 51 transcripts against three criteria, i.e., instruction, context, and logical inconsistencies in LLM outputs (Huang et al., 2025) (Cohen’s Kappa = 0.76). 91.5% had no inconsistency, while 8.5% received at least one inconsistency label. Context inconsistency was the most frequent category (5.8%), followed by instruction inconsistency (1.9%) and logical inconsistency (1.6%). Because the three categories were coded independently, their frequencies were not mutually exclusive.

A total of 51 college students voluntarily participated in this study, with ages ranging from 21 to 26 years ($M = 22.80$, $SD = 0.92$). The participants have academic backgrounds in education, computer science, and instructional technology. Before participation, participants were informed of the study purpose, procedures, and data collection practices, and informed consent was obtained.

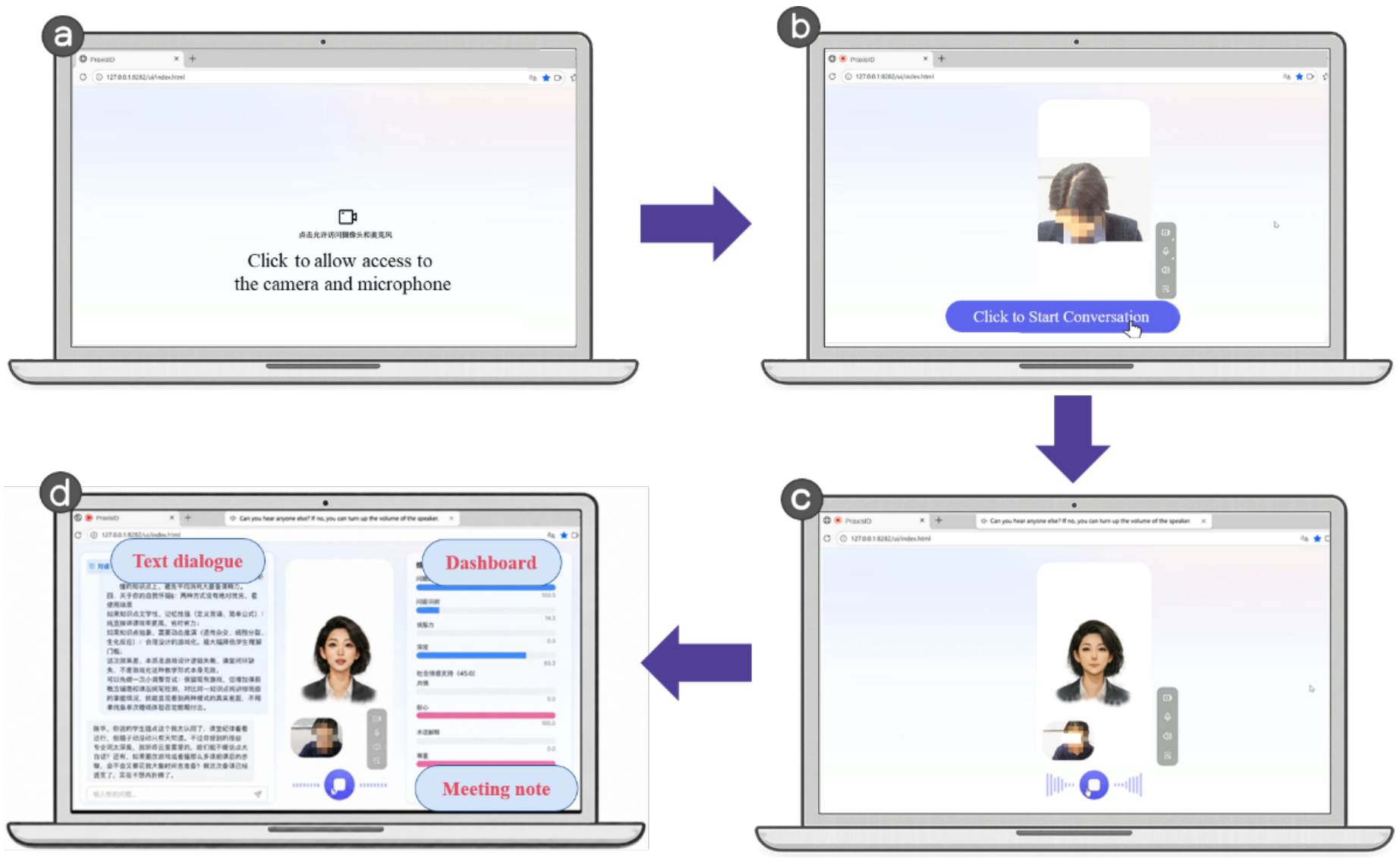

**Figure 1.** User Interaction Workflow. (a) Participant grants access to the camera and microphone. (b) Participant enters the system and clicks Start Conversation to initiate the session. (c) Participant view during spoken interaction, in which the system receives the participant’s speech input through the microphone. (d) The developer view additionally shows the dialogue transcripts.

## 3.2. Data Sources and Coding Framework

This study collected interaction data from students’ conversations with the role-playing agent. All dialogues were recorded and transcribed, serving as the primary process data. To separately measure students’ empathic responses and problem-solving behaviors during student–agent interaction, we developed two independent coding frameworks.

### *3.2.1. Empathic Responses*

Empathic responses were coded with a scheme adapted from the Empathic Communication Coding System (ECCS) (Bylund & Makoul, 2002), which rates how a speaker responds to an empathic opportunity, that is, the partner’s expression of disappointment, concern, uncertainty. Coders first read the preceding agent turn and marked whether it contained such an opportunity (e.g., “I spent weeks designing this game, and the class still went badly”). Utterances that followed an opportunity were coded on seven ordered levels, ranging from ignoring or redirecting the agent’s expressed experience to explicitly understanding the agent’s experience. Level 1 (ignoring) was assigned only when the student did not address an opportunity the agent had just offered. A task-focused utterance after an agent turn without an opportunity (e.g., a factual answer) was coded as no opportunity. No-opportunity utterances and incomplete or inaudible utterances were excluded from the analysis.

The ECCS was developed to code physicians’ responses to patients’ empathic opportunities (statements of emotion, progress, or challenge) with seven response types, from denial to shared feeling (Bylund & Makoul, 2002). We adapted it to our study context. First, empathic opportunities were redefined as the teacher’s expressions of disappointment, concern, uncertainty, or justification of her instructional decisions. Second, the response types were adjusted to a consultation context. Two well-trained research assistants coded the empathic responses. Inter-rater reliability was assessed using Cohen’s kappa (0.86). Any disagreements were resolved by discussion.

### *3.2.2. Problem-Solving Behaviors*

The students’ problem-solving coding framework was adapted from Csanadi et al. (2021). Only student utterances were coded. This framework distinguished five dimensions of problem-solving behaviors:

problem analysis, cause diagnosis, solution construction, summary and transfer, and regulation. All four dimensions have two or three subdimensional behaviors. Two well-trained research assistants coded students’ problem-solving behaviors. Inter-rater reliability was assessed using Cohen’s kappa (the average value was 0.91). Any disagreements were resolved by discussion. The detailed coding framework can be accessed here: https://doi.org/10.17605/OSF.IO/N8ECQ.

## 3.3. Identifying Empathy–Problem-Solving Joint States using Multichannel Hidden Markov Model

### *3.3.1. Constructing Empathy–Problem-Solving Sequence Objects*

To model how students’ empathic responses and problem-solving behaviors unfolded together, we represented each student’s interaction with the agent as two synchronized sequence channels: one for empathic responses and one for problem-solving behaviors. Both channels were aligned on the same coded units of student utterance. As a result, each time point recorded both the student’s empathic response (the irrelevant responses were deleted) and their problem-solving behavior. We converted these coded data into multichannel sequence objects using the TraMineR package (Gabadinho et al., 2011) in R and used them as input for the model described below.

### *3.3.2. Identifying Latent Empathy–Problem-Solving Joint States*

We used a multichannel hidden Markov model (MHMM) to identify the latent states underlying the two sequence channels. Hidden Markov models assume that observed sequences are generated by unobservable states that change over time according to transition probabilities (Rabiner, 1989). Each state is defined by its emission probabilities: the likelihood of observing each code in each channel while a student is in that state. Because the two channels were modeled together, each latent state represents a characteristic combination of empathic response and problem-solving behavior, that is, an empathy–problem-solving joint state. This approach has been used in educational and psychological research to identify latent phases and transitions in learners’ dynamic processes (Visser et al., 2002).

The model was fitted with the seqHMM package (Helske & Helske, 2019) in R. We estimated the initial state, transition, and emission probabilities by maximum likelihood using the expectation–maximization (EM) algorithm. To choose the number of states, we fitted models with two to seven hidden states and compared them using the Bayesian information criterion (BIC). BIC balances model fit against complexity, with lower values indicating a better balance (Schwarz, 1978). Considering both BIC and the interpretability of the resulting states, we retained a four-state model. We then characterized each state by its emission probabilities and described how students moved between states using the transition probabilities.

## 3.4. Identifying Empathy–Problem-Solving Trajectory Profiles Using Hierarchical Clustering

The MHMM identified the joint states underlying students’ interactions, but each state describes a student’s interaction at only one moment. To capture how empathy–problem-solving sequence trajectories evolved across the whole student-agent interaction, we analyzed each student’s full sequence of states and grouped students with similar sequences into empathy–problem-solving trajectory profiles. We used sequence analysis for this purpose because it considers not only which states occur but also their order and the transitions between them (Abbott, 1995). For each student, we decoded the most probable hidden-state sequence from the fitted model and used these sequences as input for the analyses below.

#### ***3.4.1. Measuring Trajectory Similarity using Optimal Matching***

To group students with similar trajectories, we first needed to measure how different the state sequences of any two students were. We used optimal matching (OM), a sequence analysis method originally developed to compare social sequences and life-course trajectories (Abbott & Forrest, 1986; Abbott & Tsay, 2000). OM compares two sequences by counting the edits needed to make them identical, i.e., substituting one state for another, inserting a state, or deleting a state. Each edit has a cost. The distance between two sequences is the lowest total cost of turning one into the other. Students with similar trajectories, therefore, have a small distance, whereas students with very different trajectories have a large one.

These distances depend on how the edit costs are set. We derived substitution costs from the observed transition rates between states. Substituting one joint state for another costs less when students often move directly between those two states, because such states are close to each other in the interaction process. Insertion and deletion costs account for differences in sequence length and timing, and we set them to 1, which is half the maximum substitution cost. Distances were then normalized by sequence length, so that differences in how long students interacted would not dominate the comparison. Computing these distances for every pair of students produced a distance matrix that served as input for the clustering analysis.

#### ***3.4.2. Identifying Trajectory Profiles using Hierarchical Clustering and Sequence Visualization***

We applied agglomerative hierarchical clustering with Ward’s minimum variance method (Ward, 1963) to the OM distance matrix. At each step, Ward’s method merges the two clusters whose combination least increases within-cluster variance, so students within a cluster have trajectories that are as similar as possible.

We examined solutions with two to five clusters and compared them in terms of cluster sizes and the interpretability of the resulting trajectory patterns. Finally, we retained the four-profile solution. To interpret the profiles, we combined sequence visualization with state composition analysis. Sequence index plots showed, for each profile, how states were distributed, how long they persisted, and how students moved between them. We also calculated the proportion of each joint state and the most frequent transitions within each profile. We used these results to describe and label each profile according to its temporal pattern and state composition.

## 4. Results

### 4.1. Empathy–Problem-Solving Joint States

To identify students’ latent empathy–problem-solving joint states, a series of MHMMs with two to seven hidden states were estimated. BIC values decreased as the number of states increased, with the six-state model yielding the lowest BIC value. However, inspection of the emission probabilities indicated that additional states in models with more than four states primarily reflected finer subdivisions of existing behavioral configurations rather than theoretically distinct interaction patterns. Considering model parsimony, interpretability, and the limited sample size, the four-state model was selected as the most meaningful representation of students’ empathy–problem-solving processes.

#### ***4.1.1. Four Empathy–Problem-Solving Joint States***

The MHMM analysis identified four distinct empathy–problem-solving joint states with different combinations of empathic responses and problem-solving behaviors. As shown in Figure 2, the two heatmaps present the emission probabilities of empathic responses and problem-solving behaviors across the four identified states.

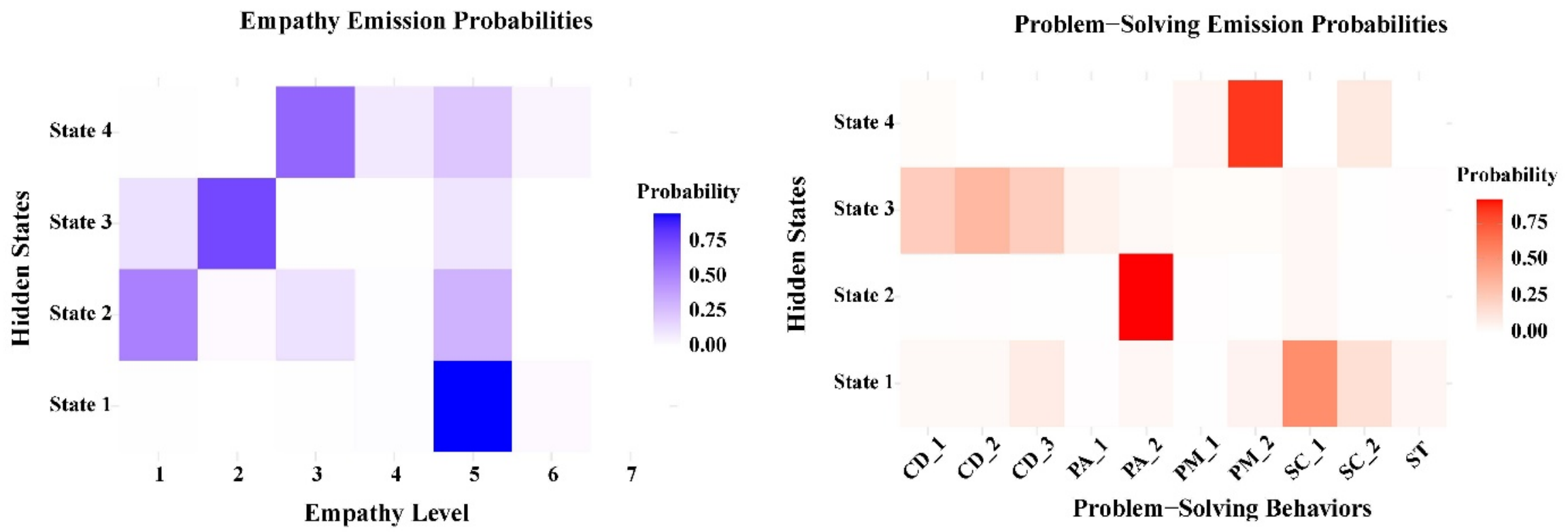

**Figure 2.** Emission probabilities of the four empathy–problem-solving joint states. Note. PA: Problem Analysis, CD: Cause Diagnosis, PM: Management and Regulated Behaviors, SC: Solution Construction, ST: Summary and Transfer. PA_1: Problem Identification; PA_2: Information Seeking; CD_1: Causal Hypothesis; CD_2: Evidence Use and Evaluation; CD_3: Mechanism Explanation; SC_1: Solution Generation; SC_2: Solution Evaluation; PM_1: Process Management; PM_2: Interactive Response and Negotiation

#### State 1: Responsive Solution

State 1 was characterized by high-level empathic responses and solution construction behaviors. Among all empathy levels, Level 5 empathy responses showed the highest emission probability in this state (0.9504). Meanwhile, problem-solving behaviors were primarily associated with solution construction, particularly solution generation (SC_1) (0.5370). This pattern suggests that when students entered this state, they not only demonstrated a deep understanding of the teacher’s instructional difficulties but also began developing targeted improvement strategies based on the problem’s context.

#### State 2: Information Inquiry

State 2 was characterized by relatively low-level empathic responses and information inquiry behaviors. In this state, Level 1 empathy responses had the highest emission probability (0.5229), while problem-solving behaviors were dominated by PA_2 (0.9140). This finding indicates that students in this state mainly focused on obtaining additional information and clarifying factual aspects of the instructional situation, with limited evidence of a deeper understanding of the teacher’s experiences and challenges.

#### State 3: Critical Diagnosis

State 3 represented a pattern combining moderate empathic responses with stronger cause diagnosis behaviors. In this state, Level 2 empathy responses exhibited the highest emission probability (0.7492), whereas problem-solving behaviors were primarily associated with cause-diagnosis behaviors (CD_1, 0.2423; CD_2, 0.3341; CD_3, 0.2397). This pattern suggests that students began to move beyond surface-level information gathering and analyze the underlying causes of the instructional problem while maintaining a certain level of contextual understanding of the teacher’s situation.

#### State 4: Acknowledging Negotiation

State 4 was characterized by moderate-level empathic responses combined with collaboration behaviors. Specifically, Level 3 empathy responses had the highest emission probability (0.6289), and problem-solving behaviors were primarily associated with collaborative and negotiative behaviors (PM_2, 0.8388). This reflects a state in which students engage with the agent to discuss possible explanations and adjustments to the instructional problem, rather than simply proposing solutions independently.

### *4.1.2. Transition Patterns among Empathy–Problem-Solving Joint States*

To better understand how students’ empathic responses and problem-solving behaviors changed dynamically throughout the student-agent interaction, this study examined the transition probabilities among the four joint states identified by the MHMM. As shown in Figure 3, the transition probability heatmap illustrates the likelihood of moving from the current state to each possible next state. Overall, the four joint states exhibited distinct patterns of state persistence and transition, with darker areas indicating higher probabilities of maintaining a given state or transitioning between specific states.

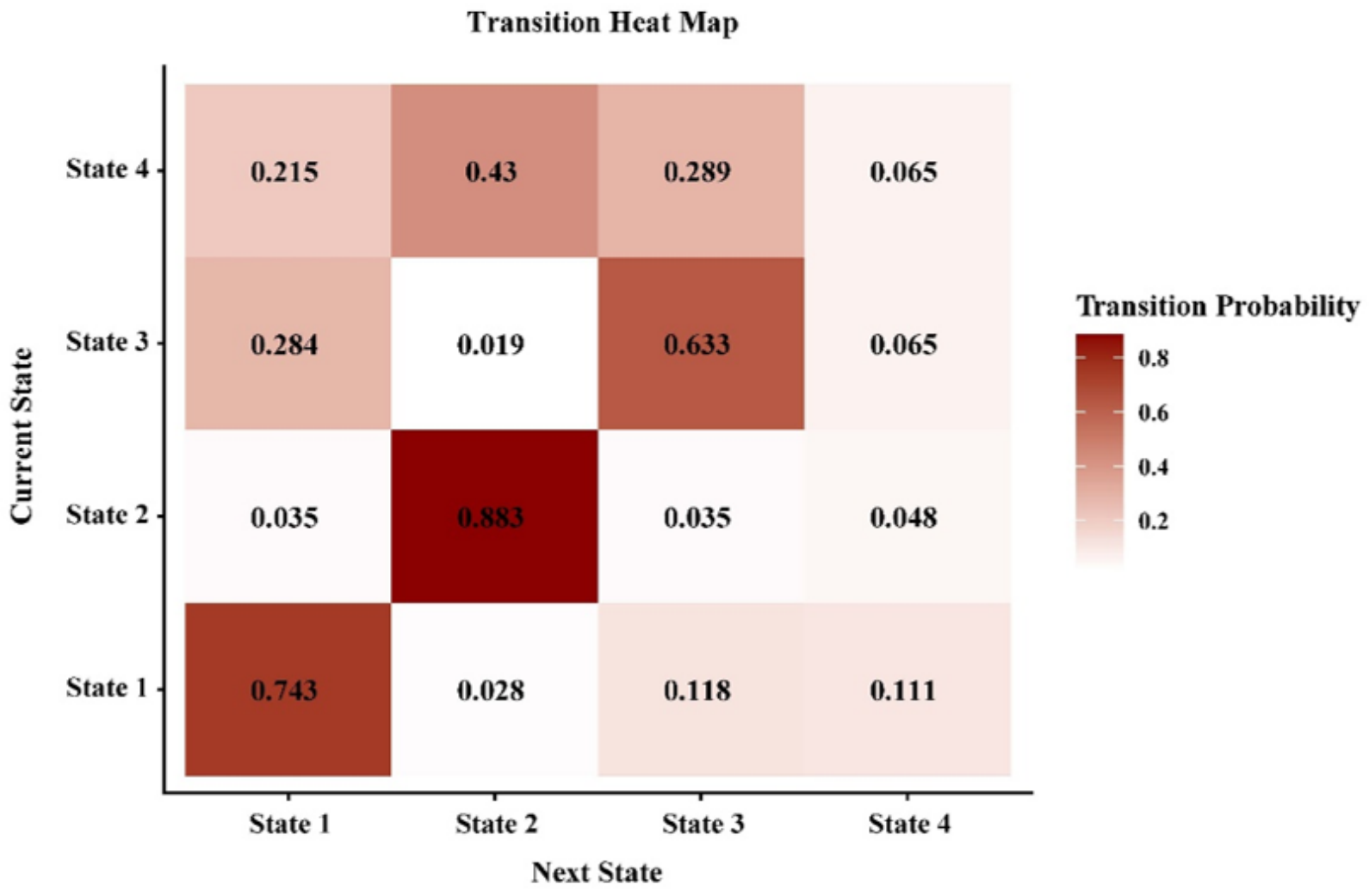

**Figure 3:** State transition probabilities of the empathy–problem-solving joint states

First, State 1 and State 2 demonstrated relatively strong state persistence. Specifically, the self-transition probability of State 1 was 0.743, while that of State 2 was 0.883. These results suggest that the solution construction state and the information inquiry state tended to be relatively stable once students entered them.

Second, State 3 showed a relatively high transition probability to State 1 (0.284), suggesting that the cause-diagnosis state may serve as an important preceding stage for solution construction. After identifying and analyzing potential causes of the instructional problem, students were more likely to move toward a high-empathy solution construction state. In addition, State 4 exhibited relatively flexible transition patterns, with its major transitions including State 4→State 2 (0.430), State 4→State 3 (0.289), and State 4→State 1 (0.215). This pattern indicates that the problem collaboration state may function as a regulatory state, allowing students to adjust their interaction strategies and move back toward information inquiry, cause diagnosis, or solution construction in response to ongoing interaction feedback.

## 4.2. Empathy–Problem-Solving Trajectory Profiles

Building on the four empathy–problem-solving joint states identified through the MHMM, we further analyzed students’ state sequences to identify distinct trajectory profiles across the entire student–agent interaction. As shown in Figure 4, hierarchical clustering yielded a four-profile solution. Figure 5 further illustrates the individual joint-state sequences within each profile, with each row representing one student and the colors indicating the four joint states. Importantly, whereas the joint states characterize momentary configurations of empathic responses and problem-solving behaviors, the trajectory profiles capture how students moved among these configurations over time. Accordingly, the four profiles were characterized by their temporal organization, including persistence, convergence, diversification, and recurrent cycling among states.

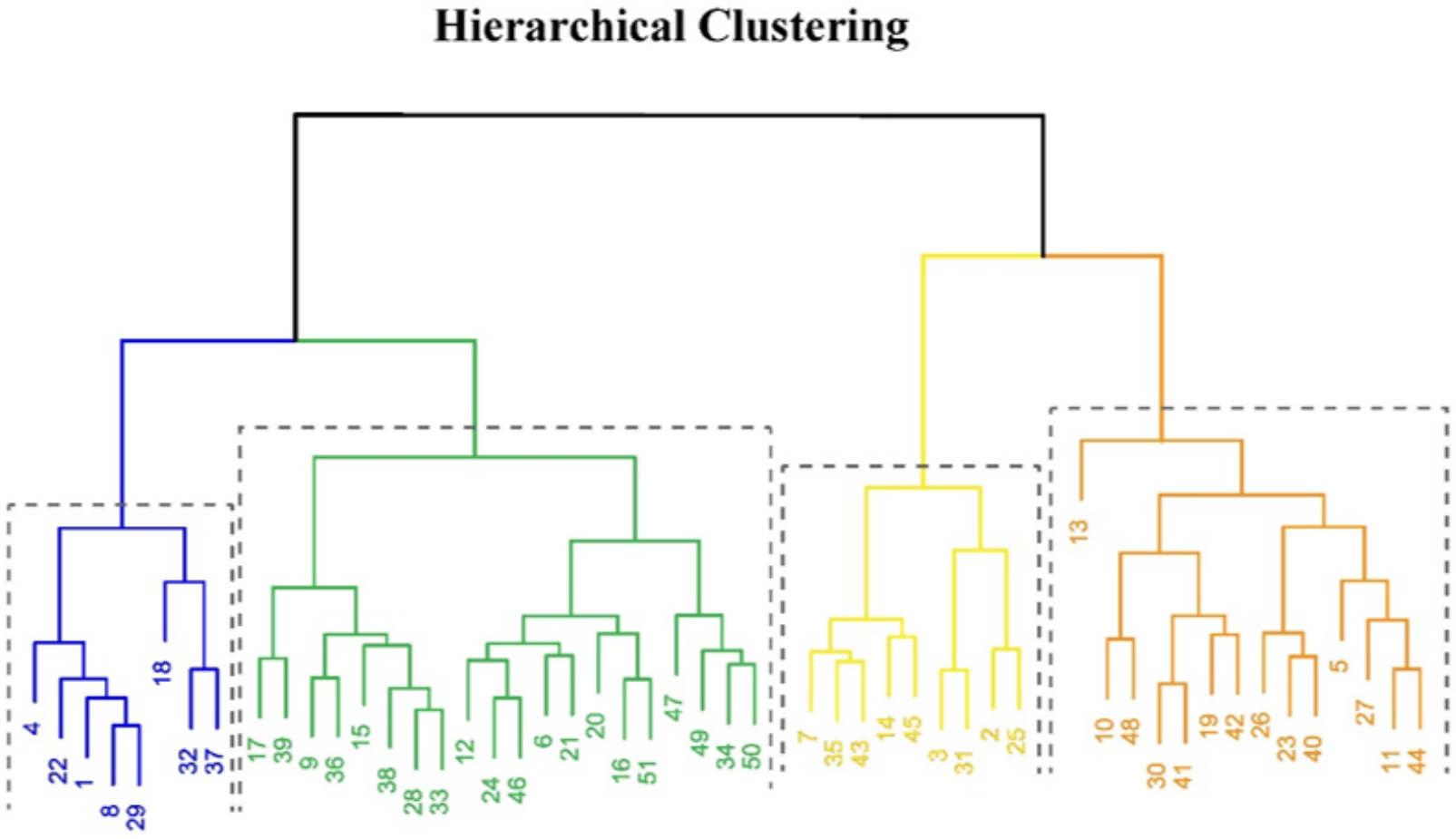

**Figure 4:** Hierarchical clustering dendrogram

### ***Cluster 1: Exploration-to-Resolution Convergence Trajectory (n = 8).***

As shown in Figure 5(a), students in this cluster displayed a relatively clear directional progression across the interaction. Their sequences generally began with an extended period dominated by State 2, followed by a transition toward State 1, which became increasingly prominent and was often sustained during the middle and later portions of the interaction. Although brief occurrences of States 3 and 4 were also observed, the overall pattern was one of convergence rather than continued alternation among states. This trajectory, therefore, reflects a process in which students initially explored and clarified the instructional situation before progressively consolidating their interaction around a more solution-oriented and empathically engaged mode of problem solving.

### ***Cluster 2: Prolonged Inquiry Trajectory (n = 9).***

Students in Cluster 2 showed the strongest temporal persistence among the four profiles. As illustrated in Figure 5(b), State 2 occupied a large proportion of their sequences and frequently persisted well into the middle or later stages of the interaction. Transitions to States 1, 3, and 4 occurred, particularly toward the later portion of some sequences, but these shifts were comparatively limited and did not substantially reorganize the overall trajectory. This pattern suggests that students in this profile devoted much of the interaction to exploring, clarifying, and acquiring information about the instructional problem, with movement toward diagnostic, collaborative, or solution-oriented engagement occurring relatively late or intermittently.

### ***Cluster 3: Progressive Diversification Trajectory (n = 14).***

Cluster 3 exhibited a more gradual expansion of the students’ interactional repertoire over time. As shown in Figure 5(c), early portions of the sequences were again largely dominated by State 2, but this initial concentration progressively gave way to more frequent occurrences of States 1 and 3, together with occasional State 4 episodes. Rather than converging strongly on a single state, as in Cluster 1, students in this profile increasingly combined multiple forms of engagement during the middle and later stages of the interaction. The trajectory, therefore, represents a progressive diversification process in which students moved beyond initial exploration and increasingly incorporated causal reasoning, solution development, and more empathic responses as their understanding of the instructional problem developed.

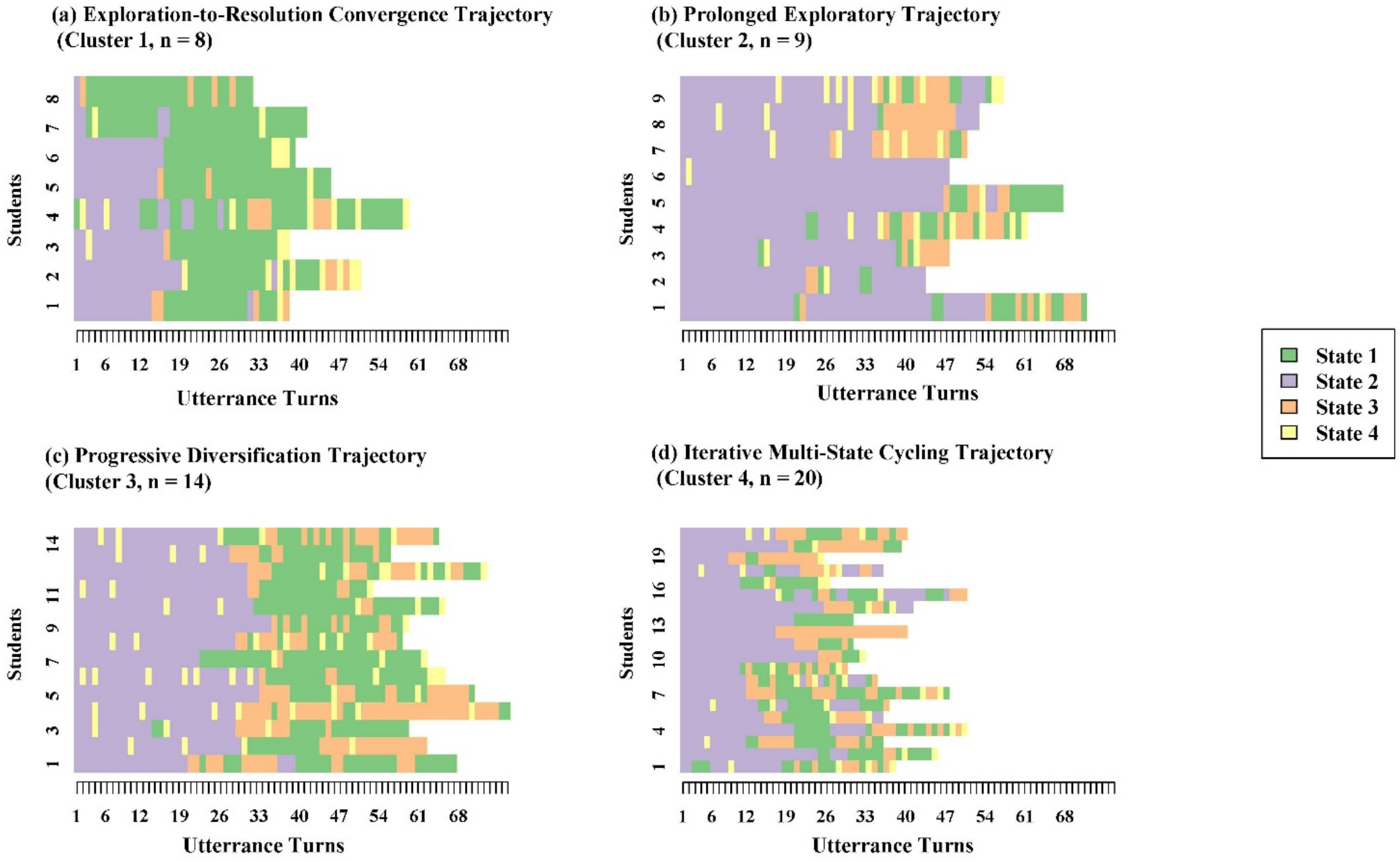

**Figure 5:** Individual sequences across four empathy–problem-solving trajectory profiles.

***Cluster 4: Iterative Multi-State Cycling Trajectory (n = 20).***
Cluster 4 showed the most recurrent alternation among the four joint states. As illustrated in Figure 5(d), students moved repeatedly among States 1, 2, 3, and 4, with multiple state changes appearing relatively early and continuing throughout much of the interaction. Compared with Cluster 3, which showed a more gradual shift from an initially dominant state toward a broader set of states, Cluster 4 was characterized by more frequent back-and-forth movement among information exploration, causal analysis, collaborative regulation, and solution-oriented activity. This pattern reflects an iterative trajectory in which students repeatedly revisited and reorganized different aspects of the problem rather than following a predominantly linear progression. Their empathy–problem-solving processes, therefore, appeared to develop through recurrent adjustment and cycling among multiple interactional modes.

# 5. Discussion

## 5.1. Empathy and Problem Solving as Intertwined Processes

Learning in collaborative problem-solving contexts involves the interplay of cognitive, affective, and social processes that jointly shape how learners interpret situations and take action (D’Mello & Graesser, 2012; Giannakos & Cukurova, 2023). This study extends this perspective by conceptualizing student–agent collaboration as an integrated empathy–problem-solving process and examining how these two dimensions dynamically unfold during problem solving. The four identified empathy–problem-solving joint states demonstrate that empathic responses and problem-solving behaviors form different configurations throughout interaction rather than occurring as independent processes. For example, the Responsive Solution State (state 1) reflected the integration of empathic understanding and solution development, whereas the Information Inquiry State (state 2) represented a more information-oriented pattern with limited empathic engagement. These findings suggest that empathy is not merely an affective response but also contributes to how learners construct, interpret, and transform their understanding of complex problems.

From a learning analytics perspective, this study contributes by integrating social-affective and cognitive process analyses within a unified modeling framework. Recent learning analytics research has increasingly emphasized the importance of moving beyond outcome-based evaluation toward process-oriented approaches that capture learners’ dynamic cognitive, affective, and behavioral changes over time (Ouhaichi et al., 2023). Rather than examining empathy and problem-solving behaviors separately, the MHMM-based approach revealed their temporal coupling and identified latent interaction patterns in student–agent collaboration. By combining behavioral coding, latent state modeling, and trajectory analysis, this study provides a more comprehensive perspective on how learners coordinate emotional understanding and cognitive actions during collaborative problem-solving with intelligent systems (Luo, 2023).

## 5.2. Heterogeneous Temporal Pathways of Empathy–Problem-Solving Coordination

The trajectory analysis identified four distinct ways in which students coordinated empathy and problem solving over the course of student–agent interaction. Importantly, these profiles were distinguished not simply by the presence of particular empathy–problem-solving states, but by how those states were organized over time. Some students showed directional movement toward a more stable mode of engagement, whereas others remained in an exploratory mode, progressively incorporated a broader range of states, or repeatedly moved among multiple states. These findings suggest substantial heterogeneity in how empathy and problem-solving become coordinated during interaction with a roly-playing agent.

The findings support relational and process-oriented accounts of empathy. Main et al. (2017) argued that empathy should not be understood exclusively as an intrapersonal attribute but also as a relational process that emerges and changes through ongoing interaction. From this perspective, the movement among empathy–problem-solving states observed here is meaningful because empathic responding may be elicited, strengthened, reduced, or reorganized as new information and interactional demands arise. At the same time, the identified profiles complicate accounts of problem-solving that imply a relatively orderly progression from problem understanding to analysis and, finally, to solution generation. The Exploration-to-Resolution Convergence Trajectory is broadly compatible with this progression, as students tended to move from information-oriented exploration to sustained solution construction. However, the Progressive Diversification and especially the Iterative Multi-State Cycling trajectories reveal a substantially less linear process. Students frequently revisited earlier activities after engaging in diagnosis or solution construction and alternated among multiple modes of engagement. This pattern is consistent with Wiltshire et al. (2018), who conceptualized collaborative problem-solving as a dynamic process in which teams may cycle through phases or move back and forth between them. It is also consistent with Rott et al. (2021), whose empirical analysis showed that actual problem-solving processes frequently contain detours, repetitions, and cycles rather than following a predetermined sequence. Thus, although phase-based accounts are useful for distinguishing functional components of problem solving, the present findings provide further evidence against treating these components as a universally fixed temporal sequence.

Previous research has reported generally positive relationships between empathy and problem-solving (Kripal & Reiter-Palmon, 2024; Yoon et al., 2020). However, the present findings suggest that this relationship may be more temporally differentiated than an overall positive association implies. Higher or more elaborated empathic responding did not simply replace lower-level responding in a uniform progression across students. Instead, empathy was embedded within different temporal configurations of information seeking, causal diagnosis, collaboration, and solution construction. In particular, the recurrent movement among states in the Iterative Multi-State Cycling profile suggests that empathy and problem-solving may be repeatedly reorganized as the interaction develops, rather than increasing together in a simple monotonic fashion. Thus, the present findings do not contradict previous evidence of a positive empathy–problem-solving relationship; rather, they suggest that when and how empathic responses become coupled with particular problem-solving activities may be as important as their overall level or frequency.

## 5.3. Implications, Limitations, and Future Directions

This study has implications for both the design of student–agent collaboration and learning analytics. First, the findings suggest that effective student–agent problem solving should not be understood solely in terms of whether students reach a solution. Students moved through different combinations of information seeking, causal diagnosis, collaboration, solution construction, and empathic responding, and these combinations were organized differently across individuals. Educational agents may therefore be more useful when they support the process of problem solving rather than simply providing information or solutions. For example, an agent could prompt students who remain in a prolonged state of information inquiry to articulate possible causes, evaluate evidence, or consider the stakeholder’s perspective. Conversely, when students move quickly toward solution construction, the agent could encourage them to revisit relevant evidence or alternative explanations. Such support would treat movement among states as part of an evolving problem solving process rather than assume that all students should follow the same fixed sequence.

The findings also have methodological implications for learning analytics. The identified trajectories show that similar behaviors may have different meanings depending on when they occur and how they connect with preceding and subsequent states. Thus, frequency based measures of empathy or problem solving alone may overlook important differences in students’ interaction processes. Combining behavioral coding with temporal models, such as hidden Markov models and sequence analysis, provides a way to examine how social, affective, and cognitive processes become coordinated over time. Such process-oriented analytics may eventually support more adaptive forms of educational AI by identifying when students are persistently exploring, moving toward solution construction, or repeatedly reorganizing their understanding.

Several limitations should be considered. First, the study involved 51 college students completing a single CPS task in an instructional design context. The identified states and trajectory profiles may therefore be specific to this population, task, and interaction setting, and their generalizability to other disciplines, age groups, problem types, or AI systems remains to be established. Second, empathy was inferred from students’ observable verbal responses. These responses represent situated empathic communication rather than students’ underlying empathic dispositions or internal emotional experiences. Finally, the present analyses are descriptive and do not establish that particular states, transitions, or trajectories cause better problem-solving or learning outcomes.

Future research should address these limitations in several ways. Larger and more diverse samples are needed to test whether the identified states and trajectories replicate across educational domains, task structures, agent designs, and interaction modalities. Future studies could also model both student and agent behaviors to examine how agent prompts, feedback, disagreement, and emotional expressions elicit transitions in students’ empathy–problem solving processes. Multimodal indicators, such as speech features, facial expressions, gaze, or physiological measures, could complement verbal coding and provide a richer account of empathic engagement. Most importantly, future work should connect temporal trajectories with independent measures of problem solving quality, learning, transfer, and student agency. Experimental studies could then examine whether adaptive agent interventions that respond to students’ emerging states can productively support transitions among information inquiry, diagnosis, collaboration, and solution construction. This would move the analysis from describing heterogeneous interaction pathways toward understanding how student–agent collaboration can be designed to support both empathic engagement and effective problem solving.

# 6. Conclusion

This study examined how students’ empathic responses and problem-solving behaviors unfolded together during collaboration with an AI agent. The analysis identified four distinct empathy–problem-solving joint states and four trajectory profiles, showing that empathy and problem solving were dynamically coordinated rather than developing as separate or uniformly progressive processes. Students differed not only in the states they exhibited, but also in how they moved among information inquiry, cause diagnosis, collaboration, and solution construction over time.

## Declaration of Conflicting Interest

The authors declared no potential conflicts of interest with respect to the research, authorship, and/or publication of this article.

## Funding

This research was supported by the Fundamental Research Funds for the Central Universities (#CCNU26XJ003, #XJ2026003501, and #CCNU26ia10). This research was also supported by the Funds for the ‘Zhufeng’ Plan for First-class Disciplines of the Faculty of Artificial Intelligence in Education, Central China Normal University (#21205926011).

## Acknowledgments

We would like to extend our profound gratitude to all the volunteer students who participated in this study.